\documentclass[draft]{agujournal2019}
\usepackage{url}
\usepackage{lineno}
\usepackage{amsmath}
\usepackage{amssymb}
\usepackage{booktabs}
\usepackage[inline]{trackchanges}
\usepackage{soul}
\usepackage{placeins}
\usepackage{float}
\usepackage{graphicx}

\graphicspath{{figures/}}

\journalname{Space Weather}

\begin{document}
\setlength{\RaggedRightRightskip}{0pt plus 3em}
\RaggedRight
\setlength{\emergencystretch}{1em}

\title{Proton Dose and Single Event Upset Calculations for the United States Satellite Fleet Under a 100-Year Solar Energetic Particle Scenario}

\authors{D. Bor\affil{1,2,3}, E. J. Oughton\affil{1,2}, R. S. Weigel\affil{1,3}, and D. Thomas\affil{3}}

\affiliation{1}{Department of Geography and Geoinformation Sciences, George Mason University, Fairfax, VA}
\affiliation{2}{GeoAI \& Earth Observation Research Group, George Mason University, Fairfax, VA}
\affiliation{3}{Space Weather Lab, George Mason University, Fairfax, VA}

\correspondingauthor{E. J. Oughton}{eoughton@gmu.edu}

\begin{keypoints}
\item The dose in silicon is estimated for two scenarios using the Bastille Day proton profile scaled to 100-year levels of peak flux and fluence.
\item The storm peak occurred 11.5~h after peak proton flux above 10~MeV in the first scenario and coincided with peak proton flux in the latter.
\item The median dose changed from 1.8--2.2 to 11--35~rad(Si) in low Earth orbit and from 1,610--1,720 to 630--710~rad(Si) in geosynchronous orbit.
\end{keypoints}

\begin{abstract}
Solar energetic particles can damage satellite electronics, degrade solar arrays and alter data stored in memory. However, the extent to which solar protons reach a satellite depends on geomagnetic cutoff rigidity, which varies along the orbit and during geomagnetic storms. During the Bastille Day event of July 2000, the disturbance storm time (Dst) index reached its minimum 11.5~h after the peak proton flux above 10~MeV. We examine how the ionizing dose in silicon and the expected number of memory upsets change when minimum Dst coincides with the proton peak. The simulations cover approximately 10,000 U.S. satellites and use the July 2000 proton flux profile, with peak flux at five energy thresholds and event fluence above 10~MeV adjusted to their respective 100-year return levels. When the storm occurs 11.5~h earlier, the median solar proton dose over 49.5~h is higher in low Earth orbit (17 versus 1.9~rad(Si)) but lower in geosynchronous orbit (642 versus 1,641~rad(Si)). Similarly, the median expected number of upsets per million bits is 0.35 compared with 0.029 in low Earth orbit and 7.3 compared with 13.6 in geosynchronous orbit. In medium Earth orbit, particles in the radiation belts contribute more to the dose than solar protons in both simulations. However, these are first-order estimates, since we consider the same 0.508~mm of aluminum shielding and IDT~7164 memory chip for all satellites. Researchers in academia and industry can therefore compare radiation exposure across satellite orbits even when detailed information on the shielding and electronic components aboard individual spacecraft is unavailable.
\end{abstract}

\section*{Plain Language Summary}
During a solar eruption, the Sun releases energetic particles that can damage satellite electronics and alter information stored in memory. Although Earth's magnetic field protects satellites from many of these particles, the extent of this protection varies during geomagnetic storms. During the Bastille Day event of July 2000, the storm reached its greatest intensity 11.5 hours after the solar proton flux peaked. We simulated an extreme solar proton event for approximately 10,000 U.S. satellites, first with this 11.5-hour interval and then with the storm at its strongest when the proton flux peaked.

The solar proton flux arriving at Earth was the same in both simulations, yet the earlier storm increased the median dose in silicon from solar protons by a factor of 8.5 in low Earth orbit and reduced it by about 61\% in geosynchronous orbit. In medium Earth orbit, particles trapped in Earth's radiation belts contributed more to the dose than solar protons in both simulations. We used the same shielding and memory chip throughout to compare the orbits, but the likelihood of damage to an individual satellite depends on its design.

\section{Introduction}\label{sec:introduction}

Solar energetic particles (SEPs), predominantly protons, can disrupt satellite operations by degrading electronic components over time \cite{barnaby_total-ionizing-dose_2006} and inducing single-event upsets in onboard memory \cite{sierawski_impact_2009}. The extent to which Earth's magnetic field shields a satellite from solar protons depends on the energy of the protons, the position of the satellite in its orbit and the prevailing geomagnetic conditions \cite{smart_review_2005}. During a geomagnetic storm, a decrease in cutoff rigidity allows lower energy protons to reach the satellite, while an increase may exclude protons that could previously reach it.

\citeA{bor_proton_exposure_2026} estimated the 100-year return levels of peak proton flux and event fluence from approximately 50 years of observations. During the Bastille Day event of July 2000, the disturbance storm time (Dst) index reached its minimum 11.5~h after the peak proton flux above 10~MeV. The authors calculated where 30~MeV protons could reach 191 satellites during this event and repeated the calculation with minimum Dst at the proton peak. In both cases, these protons had access to 10.8\% of the positions examined in low Earth orbit (LEO). However, a satellite crossing the polar cap near the peak of an SEP event may encounter a much higher proton flux than during a subsequent pass. The dose in an electronic component depends on how many protons penetrate the spacecraft shielding during each pass and how much energy they deposit in the component.

This study extends the work of \citeA{bor_proton_exposure_2026} by estimating the ionizing dose in silicon from solar protons and the expected number of memory upsets per bit for approximately 10,000 U.S. satellites. The peak flux was adjusted to its 100-year return level at each of five energy thresholds, while the duration of the Bastille Day event was adjusted to obtain the 100-year fluence above 10~MeV. The estimates cover the same 49.5~h of the proton event in both simulations, while the timing of the geomagnetic storm differs by 11.5~h. Each satellite is modeled with 0.508~mm of aluminum shielding and an IDT~7164 memory chip, whose susceptibility to proton-induced upsets was measured by \citeA{stapor1990}. We address three research questions.

\begin{enumerate}
\item How do the ionizing dose in silicon and the expected number of memory upsets per bit vary among low Earth, medium Earth (MEO), geosynchronous (GEO) and highly elliptical orbits (HEO) during the same SEP event?
\item How do these estimates change in each orbit when Dst reaches its minimum at the peak proton flux above 10~MeV rather than 11.5~h later?
\item How does the dose from solar protons compare with that from protons and electrons trapped in Earth's magnetic field over the same 49.5~h?
\end{enumerate}

In Section~\ref{sec:background}, we review previous studies of geomagnetic shielding and radiation effects on satellite electronics. The data and methods are described in Section~\ref{sec:method}. In Section~\ref{sec:results}, we compare the dose and expected number of memory upsets across orbits, examine the uncertainties in these estimates and compare the contributions of solar protons and particles in the radiation belts. We also compare the calculations with those from other radiation models and with dose measurements aboard NEXTSat-2. The implications and limitations of these findings are discussed in Section~\ref{sec:discussion}, and the conclusions are presented in Section~\ref{sec:conclusions}.

\section{Background}
\label{sec:background}

\subsection{Geomagnetic shielding and proton access}

During the September 2001 solar proton event, the northern cutoff latitude measured aboard the polar-orbiting satellites POES-15 and POES-16 varied with local time \cite{birch_cutoff_2005}. After the coronal mass ejection reached Earth, 35--70~MeV protons reached latitudes $6.5^\circ$ closer to the equator at 03:00 local time, whereas at 12:30 the cutoff shifted $4.5^\circ$ toward the pole. Furthermore, the count rate for 70--140~MeV protons peaked several hours before the arrival of the coronal mass ejection, while that for 16--35~MeV protons peaked near its arrival.

In simulations of a solar proton event at an altitude of 650~km, the effect of geomagnetic storm intensity on the absorbed dose and the number of single-event upsets depended on orbital inclination \cite{girgis_leo_2023}. In the orbit inclined at $51^\circ$, the estimated dose was 12\% higher during the storm ($\mathrm{Dst}=-210$~nT) than under quiet conditions ($\mathrm{Dst}=-7$~nT), while the number of upsets increased by only 3\%. In the orbit inclined at $98^\circ$, however, the corresponding increases were 17\% and 19\%, respectively.

\subsection{Ionizing dose and memory upsets}

Silicon-based memory chips are susceptible to ionizing radiation, which generates electron--hole pairs in the silicon and insulating oxides. While some electrons and holes recombine, the accumulation of trapped charge in the oxides can alter the threshold voltage of transistors and eventually impair their operation \cite{barnaby_total-ionizing-dose_2006}. Furthermore, a single particle interaction can generate sufficient charge to change the value of a stored bit from 0 to 1 or vice versa, although the original value can be restored by rewriting the affected bit \cite{hodson2021,sierawski_impact_2009}.

The susceptibility of memory chips to proton-induced upsets depends on both the energy of the incident protons and the design of the chip. \citeA{stapor1990} exposed the IDT~7164 memory chip to protons at five energies between 30 and 149~MeV. The measured upset cross section per bit was approximately 6.3 times as large at 149~MeV as at 30~MeV, so at the same proton fluence the expected number of upsets was higher by the same factor. The number of upsets also varied among three Tracking and Data Relay Satellites (TDRS) during the October 1989 solar particle events \cite{wilkinson_tdrs_1991}. While 249 upsets were recorded in the attitude control system aboard TDRS~1, no known upsets were reported in the corresponding systems aboard TDRS~3 and TDRS~4, which used radiation-hardened memory.

\subsection{Ionizing dose from solar protons and trapped particles}

In addition to solar protons, electrons and protons trapped in Earth's radiation belts contribute to the ionizing dose in silicon. The relative contribution of each depends in part on the thickness of the spacecraft shielding. \citeA{hands_radiation_2018} estimated the dose in silicon from trapped electrons during a week of unusually high electron fluxes in MEO. They compared this estimate with the dose from solar protons over a week of intense solar activity in October 1989, without accounting for geomagnetic shielding of the solar protons. Behind 0.5~mm of aluminum, the estimated dose from trapped electrons was about 250 times that from solar protons. However, the more energetic protons penetrated farther into the aluminum than the electrons, and behind 15~mm the estimated electron dose was only about 1.5 times the proton dose.

During the Gannon storm of May 2024, \citeA{jung_dose_2026} observed two increases in the dose rate aboard NEXTSat-2 that coincided with peaks in the solar proton flux above 50~MeV on 11 and 14~May. Meanwhile, the daily mean dose rate they attributed to protons trapped in the inner radiation belt was approximately 1,410~$\mu$Gy~h$^{-1}$ on 9~May and 774~$\mu$Gy~h$^{-1}$ on 11~May.

\section{Data and Methods}\label{sec:method}

\begin{figure}[H]
\centering
\includegraphics[width=\linewidth]{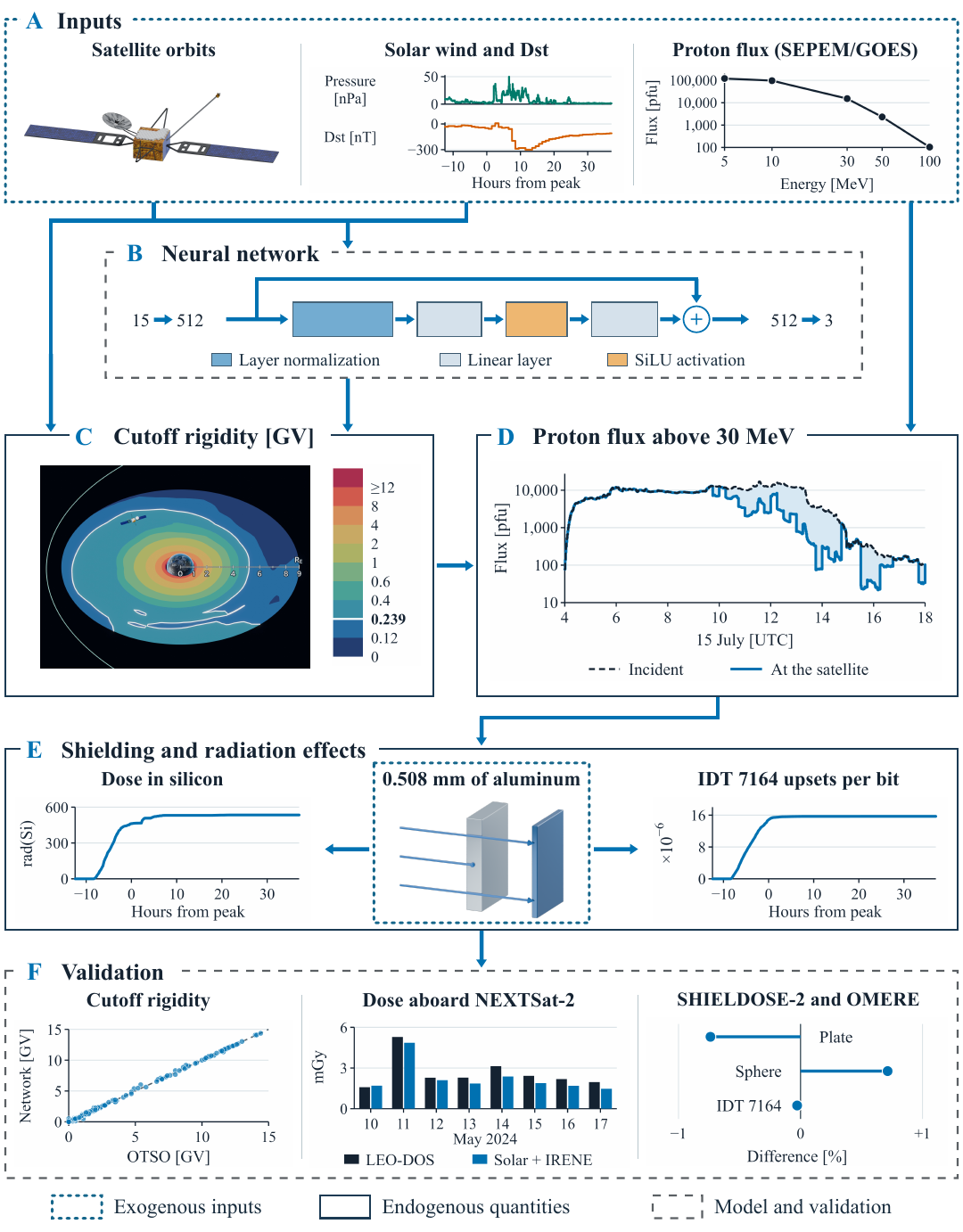}
\caption{Satellite positions and geomagnetic conditions (A) were used to estimate cutoff rigidities (C) with a neural network (B) or directly with OTSO. The proton flux above 30~MeV in D, expressed in proton flux units (pfu), and the dose in silicon and expected upsets per bit in E are for one orbit in GEO. The comparisons in F include OTSO calculations, LEO-DOS measurements and estimates from SHIELDOSE-2 and OMERE.}
\label{fig:overview}
\end{figure}

This study builds on the work of \citeA{bor_proton_exposure_2026}, who characterized the proton flux and fluence during extreme solar particle events and examined how geomagnetic shielding varies along satellite orbits. We used their 100-year solar proton scenario based on the Bastille Day event of July 2000 to estimate the ionizing dose in silicon and the expected number of upsets per bit in the IDT~7164. The estimates in Figure~\ref{fig:overview} account for geomagnetic shielding along each orbit and the energy that protons lose in aluminum. We identified approximately 10,000 U.S. satellites with valid orbital positions in January 2026 from Space-Track \cite{space_track} and the General Catalog of Artificial Space Objects (GCAT) \cite{mcdowell_gcat_2020,gcat_catalog,gcat_payload}. Most orbits were propagated from two-line element sets with the Simplified General Perturbations 4 (SGP4) model \cite{vallado_revisiting_2006}. Where the orbital data were incomplete, we reconstructed the orbits from the available elements and randomly selected values for the missing angles.

\subsection{Geomagnetic cutoffs along each orbit}
\label{sec:orbit-cutoffs}

\citeA{bor_proton_exposure_2026} used the Oulu Open-source geomagneToSphere prOpagation tool (OTSO) \cite{larsen2023} to calculate geomagnetic cutoff rigidities by tracing vertically incident protons backward from each satellite position. The rigidity scan extended from 20 to 0~GV in steps of 0.10~GV. However, tracing protons every 15~min along the orbits of approximately 10,000 satellites is computationally expensive. We therefore used a neural network trained on OTSO calculations to estimate cutoff rigidities along these orbits, as described in Section~\ref{sec:network}. Proton access is restricted below the lower cutoff rigidity, $R_l$, and unrestricted above the upper cutoff rigidity, $R_u$. Between these limits, allowed and forbidden trajectories alternate, forming the penumbra, which we approximate by an effective cutoff rigidity, $R_c$. A 30~MeV proton, for example, has a rigidity of approximately 0.239~gigavolts (GV). A decrease in $R_c$ from 0.3 to 0.2~GV would allow the proton to reach the satellite. Similarly, the estimated ionizing dose and expected number of memory upsets are highest with $R_l$ and lowest with $R_u$.

We used the Tsyganenko 2001 (T01) model to calculate the external magnetic field \cite{tsyganenko_structure_2002,tsyganenko2002}. The six inputs to T01 are the solar wind dynamic pressure, Dst, the interplanetary magnetic field components $B_y$ and $B_z$, and two measures of preceding solar wind conditions, $G_1$ and $G_2$. Whenever any of these inputs fell outside the range covered by the training storms, or the satellite was below 400~km or above 35,786~km, we used OTSO directly. At minimum Dst ($-300$~nT), we extrapolated beyond the reference range of T01. Satellites for which cutoff rigidities were calculated entirely with OTSO are classified as \emph{Direct}, while those for which we used both OTSO and the neural network are classified as \emph{Hybrid}. Since the choice of method depends in part on satellite altitude, differences in radiation exposure between these groups cannot be attributed solely to the method of estimating cutoff rigidities.

\subsection{Estimation of cutoff rigidities with a neural network}
\label{sec:network}

The vertical cutoff rigidity at a given satellite position can be approximated by the St\"ormer equation for a centered magnetic dipole \cite{smart_shea_1985},
\begin{equation}
R_{\mathrm S}=14.9\frac{\cos^4\lambda_m}{r^2}\ \mathrm{GV},
    \label{eq:stormer-surrogate}
\end{equation}
where $r$ is the geocentric distance in Earth radii and $\lambda_m$ is the magnetic latitude. However, during geomagnetic storms, changes in Earth's magnetic field can substantially alter the cutoff rigidity at the same geographic location. We trained a neural network to estimate the differences between the lower, effective and upper cutoff rigidities calculated with OTSO and the St\"ormer cutoff.

The training data comprised approximately 4.9 million cutoff rigidity calculations from 16 geomagnetic storms at altitudes ranging from 400 to 35,786~km. The Bastille Day event was excluded from both training and validation. The inputs included the geographic coordinates and altitude of the satellite, time, and the six solar wind and geomagnetic parameters described in Section~\ref{sec:orbit-cutoffs}. We standardized each variable by subtracting its mean and dividing by its standard deviation, both calculated from the training data. The neural network consisted of four residual blocks with 512 units per hidden layer \cite{he_deep_2016}. During training, we adjusted the network weights to minimize the mean squared difference between the estimated and directly calculated corrections to the St\"ormer cutoff. Furthermore, we evaluated the accuracy of these estimates during four additional geomagnetic storms in November 2000, October and November 2001, and March 2012. The network weights corresponding to the lowest validation error were subsequently used to estimate the cutoff rigidities along the satellite orbits.

Although we used the Gannon storm of May 2024 to select the network architecture, we excluded it from subsequent training and validation. During the Gannon storm, we compared the estimated cutoff rigidities with those calculated directly with OTSO under geomagnetic conditions both within and outside the training range. The comparison included the median and 95th percentile of the absolute differences in effective cutoff rigidity, as well as the percentage agreement on access for vertically incident 30~MeV protons. We specified a minimum agreement of 95\% overall and separately for the times outside the training range, excluding positions where the proton rigidity fell within the OTSO penumbra. The neural network estimates were adjusted where necessary to keep the cutoff rigidities within the range examined and to ensure that $R_l\leq R_c\leq R_u$.

A second comparison covered the 191 satellite trajectories for which \citeA{bor_proton_exposure_2026} calculated cutoff rigidities every 15~min during the Bastille Day event. The satellites were selected by semi-major axis, eccentricity, inclination and, in GEO, longitude. We compared the fractions of incident fluence above 30~MeV reaching each satellite with the neural network and with OTSO, including times when the altitude or geomagnetic conditions fell outside the training range. The criterion was that the mean absolute difference between the two estimates should increase by no more than 1 percentage point when minimum Dst coincided with the proton peak. Positions where the rigidity scan reached 20~GV were excluded from the comparison of cutoff rigidities. Among these 191 satellites, 82 were classified as operational U.S. satellites. We also calculated the dose and expected number of upsets per bit for these 82 satellites with each method. Within each simulation, the satellite trajectories and incident proton fluxes were the same for both methods.

\subsection{Particle spectrum and event timing}
\label{sec:particle-timing}

The Bastille Day proton measurements include the 12~h before the event began and the 24~h after it ended. The proton fluxes above 5, 10, 30, 50 and 100~MeV during the Bastille Day event are adjusted to obtain the 100-year peak flux at each energy threshold. However, increasing the proton flux while retaining the observed duration of the event would result in a fluence above 10~MeV approximately three times the corresponding 100-year estimate. We therefore shorten the duration of the event to approximately one third of its observed duration, while retaining the adjusted peak fluxes. The same change in duration applies at all five energy thresholds, although only the fluence above 10~MeV is constrained to its 100-year estimate.

The resulting solar proton event lasts 53.5~h, and the proton flux profile is the same in both scenarios. During the Bastille Day event, Dst reached its minimum 11.5~h after the peak proton flux above 10~MeV. In both simulations, the proton flux peaked at 04:30~Coordinated Universal Time (UTC) on 13~January 2026. Although we shortened the proton event, we kept the 11.5~h interval between the proton peak and minimum Dst in the first simulation. In the second, the geomagnetic storm began 11.5~h earlier so that Dst reached its minimum at the proton peak. The available solar wind and geomagnetic measurements in the second simulation end approximately 4~h before the end of the simulated proton event. We therefore compared the dose and expected number of memory upsets over the 49.5~h covered by both simulations. Percentage changes in the medians are relative to the simulation in which minimum Dst occurs 11.5~h after the proton peak. While the proton flux varies at 1~min intervals, the geomagnetic cutoff rigidity at each satellite position is calculated every 15~min and retained until the next calculation. Furthermore, we estimate the dose and number of upsets in the absence of geomagnetic shielding, whereby all incident protons have access to the spacecraft.

The integral proton flux above a given energy threshold includes all protons with energies exceeding that threshold. However, the energy deposited in silicon and the probability of a memory upset depend on the energy of the incident proton. The differential proton intensity, $j(E,t)$, is obtained from the integral proton intensity, $J(>E,t)$, as
\begin{equation}
j(E,t)=-\frac{\partial J(>E,t)}{\partial E},
\end{equation}
where $E$ is the proton kinetic energy in MeV and $t$ is time. The units of $J$ and $j$ are protons~cm$^{-2}$~s$^{-1}$~sr$^{-1}$ and protons~cm$^{-2}$~s$^{-1}$~sr$^{-1}$~MeV$^{-1}$, respectively. Between successive energy thresholds with nonzero fluxes, the integral proton intensity is approximated by a power law. Above 100~MeV, however, the integral flux alone provides no information on the distribution of protons among higher energies.

Additional proton measurements during the Bastille Day event are therefore obtained from the European Space Agency's Solar Energetic Particle Environment Modelling (SEPEM) Reference Data Set v3.2 \cite{crosby_sepem_2015,esa_sepem_rds_2022}. We integrated the fluxes recorded from 14 to 19~July 2000 to obtain the fluence in each energy channel. Two distributions are considered above 100~MeV, namely a power law (spectrum~B) and a power law with an exponential rollover (spectrum~C). The integral proton intensity for spectrum~B is
\begin{equation}
J_B(>E,t)=J(>100,t)
\left(\frac{E}{100}\right)^{-\gamma_B},
\qquad E\geq100\ \mathrm{MeV}.
\end{equation}
The spectral index, $\gamma_B=2.51$, is estimated by fitting a power law to the observed event fluences above 100, 300 and 500~MeV. While the spectral index remains constant throughout the simulated event, the intensity above 100~MeV, $J(>100,t)$, varies every minute.

Similarly, the differential proton intensity for spectrum~C is
\begin{equation}
j_C(E,t)=A(t)E^{-\gamma_C}
\exp\left(-\frac{E}{E_0}\right),
\qquad E\geq100\ \mathrm{MeV}.
\end{equation}
The spectral index, $\gamma_C=3.04$, and rollover energy, $E_0=829$~MeV, are estimated from the observed differential event fluences, or fluences per unit energy, at 115, 166.3, 240.5, 347.8, 503 and 727.4~MeV. Both distributions are fitted by least squares in logarithmic space. The exponential term in spectrum~C accounts for a progressively steeper decrease in proton intensity at higher energies, while the normalization factor $A(t)$ is chosen so that the integral intensity above 100~MeV is the same for both spectra at each minute. The calculations of ionizing dose and memory upsets include protons with energies between 5~MeV and 10~gigaelectronvolts (GeV). We use spectrum~B throughout the analysis and repeat the calculations with spectrum~C to determine how sensitive the estimates are to the distribution of proton energies above 100~MeV.

The sensitivity of the dose and memory upset estimates to peak flux and fluence was examined separately for the 82 satellites. At each energy, the peak flux was adjusted to the lower or upper limit of its 90\% bootstrap interval, and the event duration was adjusted to obtain the corresponding limit for the fluence above 10~MeV \cite{bor_proton_exposure_2026}. Since the intervals were estimated separately, the two sets of limits do not constitute a joint confidence interval.

\subsection{Energy dependence of geomagnetic transmission}

We use the vertical cutoff rigidity to estimate transmission and an isotropic distribution of incident protons to calculate dose. The transmission at each of the three cutoffs $R_k$, where $k\in\{l,c,u\}$, is
\begin{equation}
T_k(E,t)=\begin{cases}1,&\mathcal R(E)\geq R_k(t),\\0,&\mathcal R(E)<R_k(t),\end{cases}
\end{equation}
where $\mathcal R(E)$ is the rigidity of a proton with energy $E$ and $R_k(t)$ is the cutoff rigidity at time $t$. In the full access case, $T(E,t)=1$ at all energies. This transmission is applied to the spectrum at each energy, before the protons pass through the aluminum. However, the calculation does not resolve the arrival direction of the protons, the attitude of the spacecraft, or the pattern of allowed and forbidden trajectories in the penumbra between $R_l$ and $R_u$.

The ionizing dose in silicon is obtained by integrating the transmitted proton intensity over energy and time,
\begin{equation}
D_{g,k}=\int_{t_a}^{t_b}\int_{5}^{10^4}4\pi j(E,t)\,T_k(E,t)\,K_g(E,x)\,dE\,dt,
\label{eq:dose}
\end{equation}
where $D_{g,k}$ is the dose in rad(Si), $g$ is the shielding geometry, $x$ is the aluminum mass thickness, and $K_g$ is the dose per unit omnidirectional fluence, which includes the energy loss of the protons and their angular distribution. The factor $4\pi$ converts the intensity per steradian to omnidirectional intensity, and $t_a$ and $t_b$ are the start and end of the integration. In both scenarios, the integration begins 746~min before the peak flux above 10~MeV and covers 2,971 one-minute intervals (49.5~h).

\subsection{Primary proton dose and memory upsets}

The energy loss of protons in aluminum was calculated with the continuous slowing down approximation (CSDA) and the proton stopping power and range tables (PSTAR) of the National Institute of Standards and Technology (NIST) \cite{berger_stopping_2017}. In both simulations, we calculated the dose in silicon behind a flat aluminum plate exposed on one side and at the center of a spherical aluminum shell. Unless otherwise specified, the dose estimates refer to the flat plate. The aluminum was 0.508~mm (20~mil) thick in each geometry, and secondary particles from nuclear reactions were excluded.

The expected number of proton upsets per bit is
\begin{equation}
N_k=\int_{t_a}^{t_b}\int_{5}^{10^4}4\pi j(E,t)\,T_k(E,t)\,Q_x(E)\,dE\,dt,
\label{eq:upsets}
\end{equation}
where $N_k$ is the expected number of upsets per bit and $Q_x(E)$ is the upset cross section per bit of the IDT~7164 memory after shielding. The energy $E$ in Equation~\ref{eq:upsets} is the proton energy before it enters the aluminum, whereas the measurements of \citeA{stapor1990} refer to the energy at the chip. We first calculated how much energy a proton loses in 0.508~mm of aluminum and then evaluated the two-parameter Bendel function at the remaining energy. A proton that stops in the aluminum cannot reach the chip, so its contribution to the expected number of upsets is zero. While the path through the plate varies with the angle of incidence in the dose calculation, the path length for the memory calculation was fixed at 0.508~mm.

\citeA{stapor1990} estimated $A=16.54$~MeV and $B=12.99$~MeV for the IDT~7164 from measurements at five proton energies between 30 and 149~MeV at the chip. We therefore calculated the contribution from this interval separately to determine how much of each estimate depends on extrapolation. The estimates refer to the IDT~7164 in each orbit, irrespective of the memory installed on the spacecraft. The energy grid has 4,097 points. Halving the number of points to 2,049 changes the dose and upset counts by less than 1\% wherever they are not negligible.

The comparison between the CSDA and SHIELDOSE-2 \cite{seltzer_shieldose_1994} used the proton fluence transmitted above the effective cutoff $R_c$ at TDRS~3 over the full 53.5~h of the simulated event. We interpolated the differential fluence onto the 299 proton energies in SHIELDOSE-2, ranging from 0.1 to 2,000~MeV. The dose in silicon from primary protons was calculated at a depth of 0.508~mm in aluminum irradiated from one side and at the center of an aluminum sphere of radius 0.508~mm irradiated from all directions. The comparison of memory upset rates with OMERE version 5.9.5.41309 \cite{trad_omere} used the same 49.5~h as the fleet calculations. We estimated the proton spectrum at the chip along the orbit of TDRS~3 with spectrum~B, the effective cutoff and the 11.5~h interval between the proton peak and minimum Dst observed in July 2000. The OMERE report lists the daily upset rate for a device with one sensitive memory cell. We divided the expected number of upsets per bit over the 49.5~h by the duration in days to compare the two rates.

\subsection{Dose from the radiation belts and earlier solar proton events}
\label{sec:background-radiation}

The mean fluxes of trapped protons and electrons were estimated with the AP9 and AE9 models, respectively, in the International Radiation Environment Near Earth (IRENE) software \cite{ginet_ae9_2013,irene_api_2024}. We calculated the dose along individual trajectories for the 82 satellites used to compare the neural network with direct tracing, as well as for all other satellites in MEO and GEO. The dose from the radiation belts includes contributions from trapped protons, trapped electrons and bremsstrahlung, the X-rays emitted as electrons slow down in the aluminum shielding. We compared this dose with that from solar protons over the same 49.5~h. The same mean fluxes were used in both simulations, so the dose from the radiation belts did not vary with the timing of the storm. At TDRS~3 and SensorSat (ORS-5), we also estimated each contribution separately and calculated the expected number of upsets due to trapped protons. The accumulated dose from the radiation belts since launch was estimated by multiplying the mean daily dose in the January 2026 orbit by the number of days between launch and the simulated event.

Since most satellites in LEO have nearly circular orbits, we calculated the mean daily dose for a grid of circular orbits and interpolated between the altitudes and inclinations nearest to each satellite. The interpolation was linear in inclination, while the logarithm of the dose was interpolated between altitudes. If either neighboring value was zero, the dose itself was interpolated. Satellites with eccentricities above 0.01 or with altitudes or inclinations outside the grid were treated individually. The interpolated estimates were compared with the mean daily doses calculated along the trajectories of 20 satellites selected at random from within the grid. Behind the 0.508~mm aluminum plate, the median ratio of the interpolated dose to the dose calculated along the trajectory was 0.93 for trapped protons and 0.99 for electrons including bremsstrahlung.

The proton measurements extend through 7 April 2025, by which time 75 of the 82 satellites used in the comparison with OTSO had been launched. We summed the fluence in each energy channel for solar particle events that peaked between the launch of each satellite and 7 April 2025, counting overlapping portions of the event intervals only once. The estimates exclude gaps in the measurements, including 242 days in 2020. The dose from these events was calculated first with full access and then with geomagnetic shielding. In the second calculation, the accumulated fluence was distributed uniformly over the 14.5~h preceding the onset of the Bastille Day geomagnetic storm, and the cutoffs were applied along each satellite's January 2026 orbit. The estimated dose with shielding refers to the same pre-storm conditions for all events, although the geomagnetic field and satellite positions varied from event to event.

\subsection{Sensitivity to incomplete orbital information}

The proportion of satellites with missing orbital angles varied considerably among the four orbital regimes in Table~S1 of the supporting information. Since geomagnetic shielding varies with satellite position, we examined whether the choice of these angles could alter our conclusions regarding the effect of storm timing on the estimated ionizing dose and expected number of memory upsets. Within each orbital regime, satellites with complete orbital information were ranked according to their estimated dose. The minimum and maximum possible median doses for the entire population were then calculated by assigning satellites with incomplete orbital information the lowest and highest ranks, respectively. The same procedure was applied to the expected number of upsets per bit under both scenarios.

However, orbital information was incomplete for more than half of the satellites in HEO. Consequently, the available orbital information alone was insufficient to establish an upper limit on the median dose. We repeated the proton tracing and radiation calculations twice with different randomly selected orbital angles, while retaining the remaining orbital parameters and geomagnetic conditions.

\subsection{Dose measurements aboard NEXTSat-2}
\label{sec:leodos}

During the Gannon storm in May 2024, the Low Earth Orbit Space Radiation Dosimeter (LEO-DOS) aboard NEXTSat-2 recorded the absorbed dose rate in silicon at 2~min intervals. The satellite operates at an altitude of approximately 550~km, with the silicon sensor shielded on either side by 10~mm of A-150 tissue-equivalent plastic \cite{nam_leodos_2024}. Since the measured dose includes contributions from solar protons and particles trapped in Earth's magnetic field, we compared the measurements with estimates of the dose from solar protons alone and subsequently with the combined dose from both sources. The shielding on either side of the sensor was approximated by 1.8~g~cm$^{-2}$ of aluminum, with equal contributions from both sides.

The position of NEXTSat-2 at each measurement time was calculated with SGP4 from the two-line element set closest in time. While the dose rates were recorded every 2~min, the proton fluxes from Geostationary Operational Environmental Satellite~16 (GOES-16) and the geomagnetic inputs were available at 5~min intervals. Each dose measurement was associated with the closest available proton and geomagnetic measurements, with a maximum time difference of 2.5~min. Missing solar wind measurements were supplemented with hourly OMNI observations, including those used to calculate $G_1$ and $G_2$, while Dst was obtained hourly. The effective cutoff rigidity was estimated at each 2~min measurement time by the procedure in Sections~\ref{sec:orbit-cutoffs} and~\ref{sec:network}.

The solar proton dose was estimated from the proton fluxes above 30, 50 and 100~MeV measured by GOES-16 during the May 2024 storm. At each energy threshold, the measured flux was multiplied by the corresponding calibration factor derived from simultaneous GOES-16 and SEPEM observations in September 2017. Protons below 30~MeV were excluded since their range in aluminum was insufficient to penetrate the shielding, while spectra~B and~C were used to extend the proton spectrum above 100~MeV to 10~GeV. Furthermore, the dose from solar protons was calculated with and without geomagnetic shielding for spectrum~B. The contributions from trapped protons, electrons and bremsstrahlung were estimated as described in Section~\ref{sec:background-radiation}.

The accumulated dose was obtained by integrating the contributions from solar protons, trapped protons, trapped electrons and bremsstrahlung over the measurement intervals. Similarly, the measured dose was obtained by integrating the LEO-DOS dose rates over the same intervals. Although the accumulated doses may be similar, overestimates at some satellite positions may offset underestimates elsewhere. In addition to the percentage difference in accumulated dose relative to the measured dose, the mean absolute difference between the measured and estimated dose rates was calculated.

Since the relative contributions of solar protons and particles in the radiation belts vary along the orbit, the measurements were grouped according to the McIlwain parameter $L$, which identifies the magnetic shell traversed by the satellite. The four groups comprised $L<2.5$, $2.5\leq L\leq4$, $4<L<8$ and $L\geq8$. Particular attention was given to the polar regions ($L\geq8$), where geomagnetic shielding is weaker. Successive groups of polar measurements separated by more than 10~min were considered separate passes, and the mean measured and estimated dose rates were compared for each pass.

At selected positions along the orbit of NEXTSat-2, we repeated the calculations with OTSO to assess how uncertainties in the estimated cutoffs affected the dose from solar protons. Between 10 and 17~May, we selected 16 polar positions and 8 positions from each of the other three ranges of $L$ per day, all from positions where the neural network had been used. An additional 10 polar positions per day were selected between 1 and 7~May. Within each group, half the positions were selected randomly from the upper quartile of proton fluxes above 30~MeV and the remainder from the lower three quartiles, without replacement. Proton access was determined from the effective cutoff rigidity, including where the rigidity of a 30~MeV proton fell within the penumbra. Since small differences in cutoff rigidity near 0.239~GV may alter access for 30~MeV protons, we repeated the OTSO calculations at positions with estimated cutoffs between 0.20 and 0.40~GV, reducing the rigidity step from 0.10~GV to 0.02 and 0.01~GV.

\section{Results}\label{sec:results}

\subsection{Ionizing dose and memory upsets by orbit}

When Dst reached its minimum at the peak proton flux above 10~MeV rather than 11.5~h later, the median dose in silicon from solar protons increased by 751.8\% in LEO, whereas it decreased by 60.9\% in GEO. Across the lower, effective and upper geomagnetic cutoffs, the median dose increased from 1.8--2.2 to 11--35~rad(Si) in LEO and decreased from 1,610--1,720 to 630--710~rad(Si) in GEO. Even with this increase, the median dose in LEO remained the lowest of the four orbital regimes in Table~\ref{tab:medians}. Without geomagnetic shielding, the estimated dose was the same in all four orbits.

\begin{table}[!htbp]
\centering\small
\caption{Median solar proton dose in silicon behind a 0.508~mm aluminum plate irradiated from one side and median expected upsets per million bits in the IDT~7164 over 49.5~h (spectrum~B, $R_c$). Percentage changes were calculated from the unrounded medians relative to the case with minimum Dst 11.5~h after the proton peak.}
\label{tab:medians}
\renewcommand{\arraystretch}{0.88}
\setlength{\tabcolsep}{4pt}
\resizebox{\linewidth}{!}{\begin{tabular}{@{}lrrrrrr@{}}
\toprule
& \multicolumn{3}{c}{Dose [rad(Si)]} & \multicolumn{3}{c}{Expected upsets per bit [$10^{-6}$]} \\
\cmidrule(lr){2-4}\cmidrule(lr){5-7}
Orbit & 11.5~h later & At peak & Change [\%] & 11.5~h later & At peak & Change [\%] \\
\midrule
LEO & 1.95 & 16.61 & $+751.8$ & 0.02898 & 0.351 & $+1{,}111.1$ \\
MEO & 1,922 & 1,421 & $-26.1$ & 10.68 & 9.716 & $-9.0$ \\
GEO & 1,641 & 642.3 & $-60.9$ & 13.6 & 7.27 & $-46.6$ \\
HEO & 3,654 & 1,353 & $-63.0$ & 16.58 & 9.549 & $-42.4$ \\
\bottomrule
\end{tabular}
}
\end{table}

\begin{figure}[!ht]
\centering
\includegraphics[width=\linewidth]{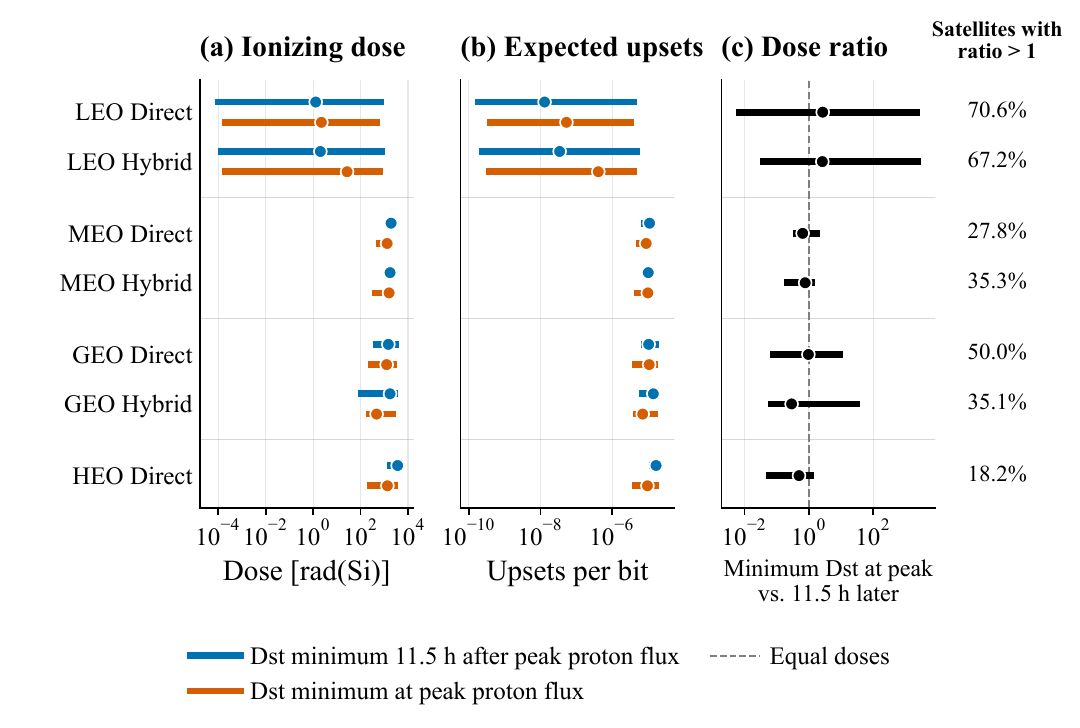}
\caption{The median and the 5th and 95th percentiles were calculated for the dose in silicon (a), expected upsets per bit (b) and dose ratio (c). Each satellite's dose when minimum Dst coincided with peak proton flux was divided by its dose when minimum Dst occurred 11.5~h later.}
\label{fig:response}
\end{figure}

Similarly, the median expected number of upsets per bit increased in LEO and decreased in MEO, GEO and HEO. In LEO, both estimates increased in the \emph{Direct} and \emph{Hybrid} groups, although the increase in median dose was greater in the \emph{Hybrid} group. Within each group, the range of individual doses in Table~S8 was much wider than the difference between the two group medians. Across both groups in Figure~\ref{fig:response}c, 67.5\% of satellites in LEO received a higher dose when minimum Dst coincided with the proton peak, compared with 38.2\% in GEO.

\subsection{Sensitivity to missing orbital angles}

Orbital angles were missing for 2.3\% of satellites in LEO, compared with 63.6\% in HEO. When minimum Dst coincided with the proton peak, the median dose and expected number of upsets per bit increased in LEO and decreased in MEO and GEO regardless of the values assigned to the missing angles. In HEO, both estimates decreased with each of the three sets of orbital angles examined. However, a different choice of angles could reverse the result since more than half the satellites in HEO lacked this information.

\subsection{Geomagnetic shielding and proton exposure at individual satellites}

\begin{figure}[!ht]
\centering
\includegraphics[width=\linewidth]{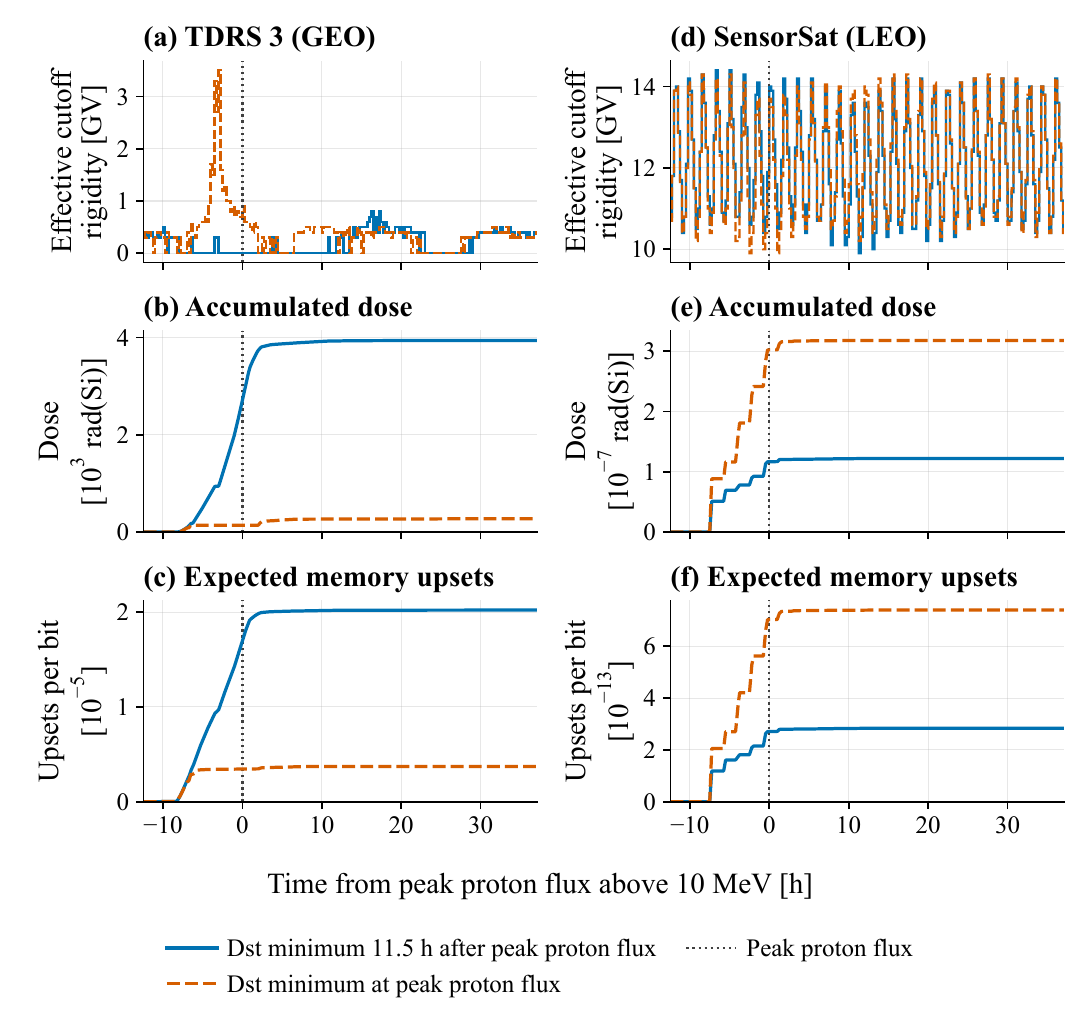}
\caption{Effective cutoff rigidity, accumulated dose in silicon and expected upsets per bit were estimated for TDRS~3 in GEO (a--c) and SensorSat in LEO (d--f).}
\label{fig:history}
\end{figure}

At TDRS~3 in GEO, the effective cutoff rigidity in Figure~\ref{fig:history}a was 0~GV at the proton peak when minimum Dst occurred 11.5~h later. When minimum Dst coincided with the proton peak, the cutoff increased to 0.9~GV, excluding protons with energies below approximately 360~MeV. Over 49.5~h, the dose at TDRS~3 decreased by 93.0\%, compared with a median decrease of 60.9\% in GEO, while the expected number of upsets per bit decreased by 81.6\%. At TDRS~F5, the other geosynchronous satellite in Table~\ref{tab:selected}, both estimates increased.

At SensorSat in LEO, however, the effective cutoff rigidity varied between approximately 10 and 14~GV. Even a proton with an energy of 10~GeV, the highest energy considered here, has a rigidity of only 10.9~GV. Such protons could therefore reach SensorSat only during the short intervals in Figure~\ref{fig:history}d--f when the cutoff fell below 10.9~GV.

\subsection{Sensitivity to the proton spectrum and geomagnetic cutoff rigidity}

The estimated dose varied more with the choice of geomagnetic cutoff than with the shape of the proton spectrum above 100~MeV. Across both simulations, the median difference in dose between the lower and upper cutoffs was 0.005~rad(Si) in the \emph{Direct} group and 0.18~rad(Si) in the \emph{Hybrid} group. By comparison, the median absolute difference between spectra~B and~C was less than 0.001~rad(Si) in either group. Since most satellites in Table~S2 were in LEO, these medians largely reflect conditions in LEO.

Most of the expected upsets at TDRS~3 were attributable to protons that reached the memory chip with energies between 30 and 149~MeV, the range examined in the laboratory. At SensorSat, however, all the expected upsets depended on extrapolation beyond this range. Although few upsets were expected with either spectrum, the estimate for spectrum~B exceeded that for spectrum~C by more than four orders of magnitude. In LEO, all expected upsets depended on extrapolation for 28.4\% of satellites when minimum Dst occurred 11.5~h after the proton peak and for 22.7\% when the two coincided.

\begin{table}[!htbp]
\centering\small
\caption{Solar proton dose in silicon [rad(Si)] behind the aluminum plate and at the center of the spherical shell, and expected upsets per bit over 49.5~h at $R_c$. The times refer to minimum Dst relative to the peak flux above 10~MeV. The final column is the percentage of upsets attributable to protons with energies of 30--149~MeV at the chip.}
\label{tab:selected}
\resizebox{\linewidth}{!}{\begin{tabular}{lllrrrr}
\toprule
Satellite & Spectrum & Minimum Dst & Plate & Sphere & Upsets per bit & 30--149 MeV (\%) \\
\midrule
TDRS~3 & B & 11.5~h after peak & 3941 & $1.243\times10^{4}$ & $2.021\times10^{-5}$ & 81.3 \\
TDRS~3 & B & At peak & 274.4 & 912.1 & $3.717\times10^{-6}$ & 79.7 \\
TDRS~3 & C & 11.5~h after peak & 3940 & $1.243\times10^{4}$ & $2.024\times10^{-5}$ & 81.0 \\
TDRS~3 & C & At peak & 274.3 & 912.1 & $3.749\times10^{-6}$ & 78.4 \\
TDRS~F5 & B & 11.5~h after peak & 721.8 & 2312 & $9.507\times10^{-6}$ & 86.7 \\
TDRS~F5 & B & At peak & 1750 & 5029 & $1.312\times10^{-5}$ & 82.4 \\
TDRS~F5 & C & 11.5~h after peak & 721.7 & 2312 & $9.535\times10^{-6}$ & 85.9 \\
TDRS~F5 & C & At peak & 1750 & 5029 & $1.315\times10^{-5}$ & 81.9 \\
SensorSat & B & 11.5~h after peak & $1.222\times10^{-7}$ & $2.444\times10^{-7}$ & $2.835\times10^{-13}$ & 0.0 \\
SensorSat & B & At peak & $3.181\times10^{-7}$ & $6.361\times10^{-7}$ & $7.393\times10^{-13}$ & 0.0 \\
SensorSat & C & 11.5~h after peak & $7.428\times10^{-12}$ & $1.486\times10^{-11}$ & $1.724\times10^{-17}$ & 0.0 \\
SensorSat & C & At peak & $2.459\times10^{-11}$ & $4.918\times10^{-11}$ & $5.719\times10^{-17}$ & 0.0 \\
\bottomrule
\end{tabular}
}
\end{table}

\begin{figure}[htbp]
\centering
\includegraphics[width=\linewidth]{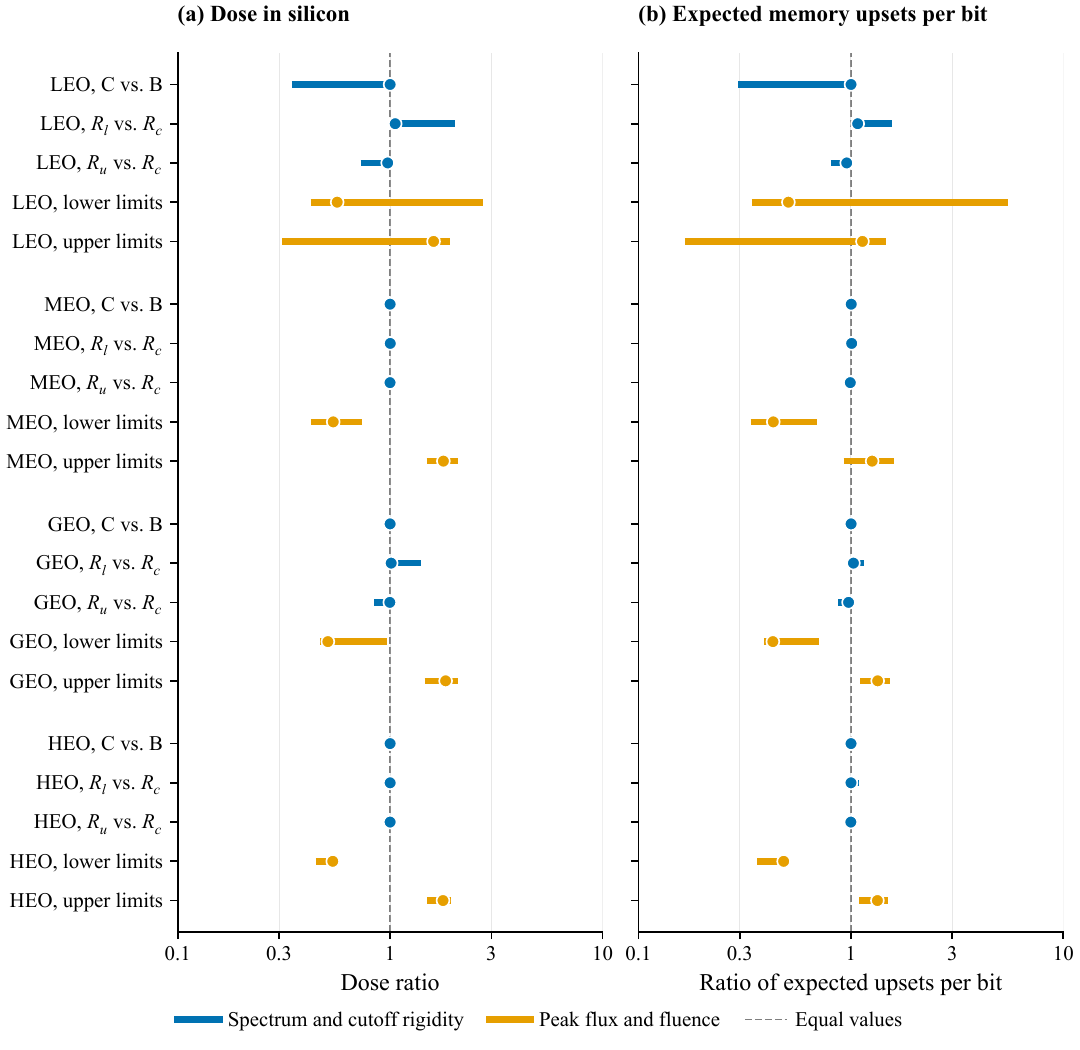}
\caption{The dose in silicon (a) and expected upsets per bit (b) are expressed as ratios to their values for spectrum~B, $R_c$ and the 100-year peak flux and fluence. The median and the 5th and 95th percentiles were calculated across satellites in each orbit. The lower and upper limits refer to the 90\% bootstrap intervals for peak flux and fluence. Minimum Dst occurred 11.5~h after peak proton flux.}
\label{fig:sensitivity}
\end{figure}

The dose estimates in Figure~\ref{fig:sensitivity}a also varied more with peak flux and event fluence than with the choice of spectrum. Among the 82 satellites in Table~S3, the median reduction in dose ranged from 31.6\% to 49.1\% across orbits and storm timings when peak flux and fluence were set at the lower limits of their 90\% bootstrap intervals. At these lower limits, the event lasted longer, and 8.9\% of the fluence above 100~MeV arrived before the start of the 49.5~h interval. At the upper limits, the dose generally increased, whereas the change in expected upsets per bit depended on the timing of the storm. In GEO, for example, the expected number of upsets per bit increased by a median of 33.7\% when minimum Dst occurred 11.5~h after the proton peak, but decreased by a median of 17.8\% when the two coincided.

\subsection{Relative contributions of solar protons and particles in the radiation belts}

\begin{figure}[H]
\centering
\includegraphics[width=\linewidth]{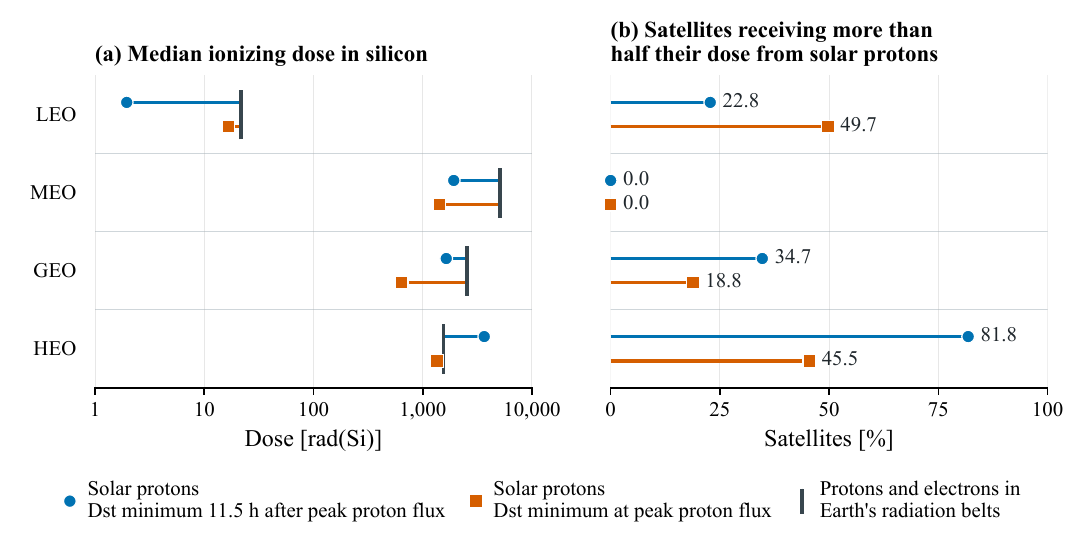}
\caption{The median dose in silicon over 49.5~h was estimated separately for solar protons and particles in Earth's radiation belts (a). The percentages in (b) refer to satellites in each orbital regime that received more than half their dose from solar protons. The electron dose includes bremsstrahlung X-rays produced in the aluminum shielding.}
\label{fig:background}
\end{figure}

In LEO, the median dose from particles in the radiation belts exceeded that from solar protons over 49.5~h in both simulations. However, the proportion of satellites in LEO for which solar protons contributed more than half the dose increased from 22.8\% to 49.7\% when minimum Dst coincided with the proton peak. In GEO, the corresponding proportion in Figure~\ref{fig:background}b decreased from 34.7\% to 18.8\%, while in HEO the number of satellites receiving most of their dose from solar protons decreased from 9 to 5 out of 11. In MEO, particles in the radiation belts accounted for most of the dose at every satellite in both simulations.

At TDRS~3, solar protons accounted for 65.3\% of the combined dose when minimum Dst occurred 11.5~h after the proton peak and only 11.6\% when the two coincided. In contrast, trapped protons and electrons contributed nearly equal shares of the dose at SensorSat and together accounted for almost the entire dose in Table~S5b. The expected number of upsets from trapped protons exceeded that from solar protons at SensorSat, whereas the estimated contribution from trapped protons at TDRS~3 was zero.

Among the 82 U.S. satellites examined separately, 75 had been launched by 7~April 2025, the last day of the proton measurements. The cumulative doses in Table~S4 cover solar proton events recorded between launch and that date. At TDRS~3, the dose from the simulated event with minimum Dst 11.5~h after the proton peak was equivalent to 20.2\% of this cumulative dose. In each of the four orbits, the median solar proton dose during the simulated event was less than 1\% of the median dose accumulated from the radiation belts since launch. These medians were calculated for the full fleet in Table~S5a.
\FloatBarrier

\subsection{Comparison of neural network estimates with direct tracing}
\label{sec:cutoff-comparison}

During the Gannon storm, the median absolute difference in effective cutoff rigidity between the neural network and OTSO was 0.04~GV, and the 95th percentile was 0.29~GV. The two methods agreed on whether 30~MeV protons could reach the satellite at 96.4\% of the positions and times examined outside the penumbra. However, when geomagnetic conditions were outside the range used to train the network, agreement was 93.4\%, below the 95\% criterion specified in Section~\ref{sec:network}.

Across the 191 trajectories during the simulated Bastille Day event, the mean absolute difference in the fraction of fluence transmitted above 30~MeV increased from 4.0 to 7.7 percentage points when minimum Dst coincided with the proton peak. This increase exceeded the limit of 1 percentage point specified in Section~\ref{sec:network}. The neural network estimates required adjustment at 43.7\% of the positions along these trajectories to keep the lower, effective and upper cutoffs in order and within the range of rigidities examined.

Among the 82 U.S. satellites in Table~S6, the median absolute differences over both simulations were 77~rad(Si) for dose and 0.44 expected upsets per million bits. When minimum Dst coincided with the proton peak, the median absolute difference in dose increased in LEO but decreased in GEO. These comparisons included positions where the fleet estimates relied on OTSO alone.

\subsection{Comparison with SHIELDOSE-2 and OMERE}

At TDRS~3, the CSDA and SHIELDOSE-2 estimates of the dose from primary protons over 53.5~h differed by less than 1\% for both shielding geometries in Table~S7. Similarly, the expected rate of memory upsets per bit in the IDT~7164 over 49.5~h agreed with the OMERE estimate to three significant figures. The OMERE comparison was limited to the simulation in which Dst reached its minimum 11.5~h after the proton peak.

\FloatBarrier

\subsection{Measured and estimated dose aboard NEXTSat-2}
\label{sec:leo-results}

Between 10 and 17~May 2024, the estimated dose from solar protons alone was 74.3\% below the dose measured by LEO-DOS aboard NEXTSat-2. With the contribution from the radiation belts included, the estimated dose was 15.3\% below the measured dose, while the mean absolute difference in dose rate decreased from 101 to 57~$\mu$Gy~h$^{-1}$. The combined dose differed by less than 1\% between spectra~B and~C. The largest improvement occurred at $L<2.5$ in Figure~\ref{fig:leo-dos}b, where the dose from solar protons alone would have been 26.7\% below the measured dose even in the absence of geomagnetic shielding. At $2.5\leq L\leq4$, however, the combined dose remained 55.8\% below the measured dose.

Near the poles ($L\geq8$), the contribution from the radiation belts was negligible, and the estimated dose from solar protons was equivalent to 90.3\% of the measured dose. Although we underestimated the accumulated dose near the poles, the mean dose rate was overestimated during approximately half of the individual passes. The daily doses during the polar passes in Figure~\ref{fig:leo-dos}c--e were highest on 11~May, with a smaller peak on 14~May.

\begingroup
\setlength{\intextsep}{8pt}
\begin{figure}[H]
\centering
\includegraphics[width=\linewidth]{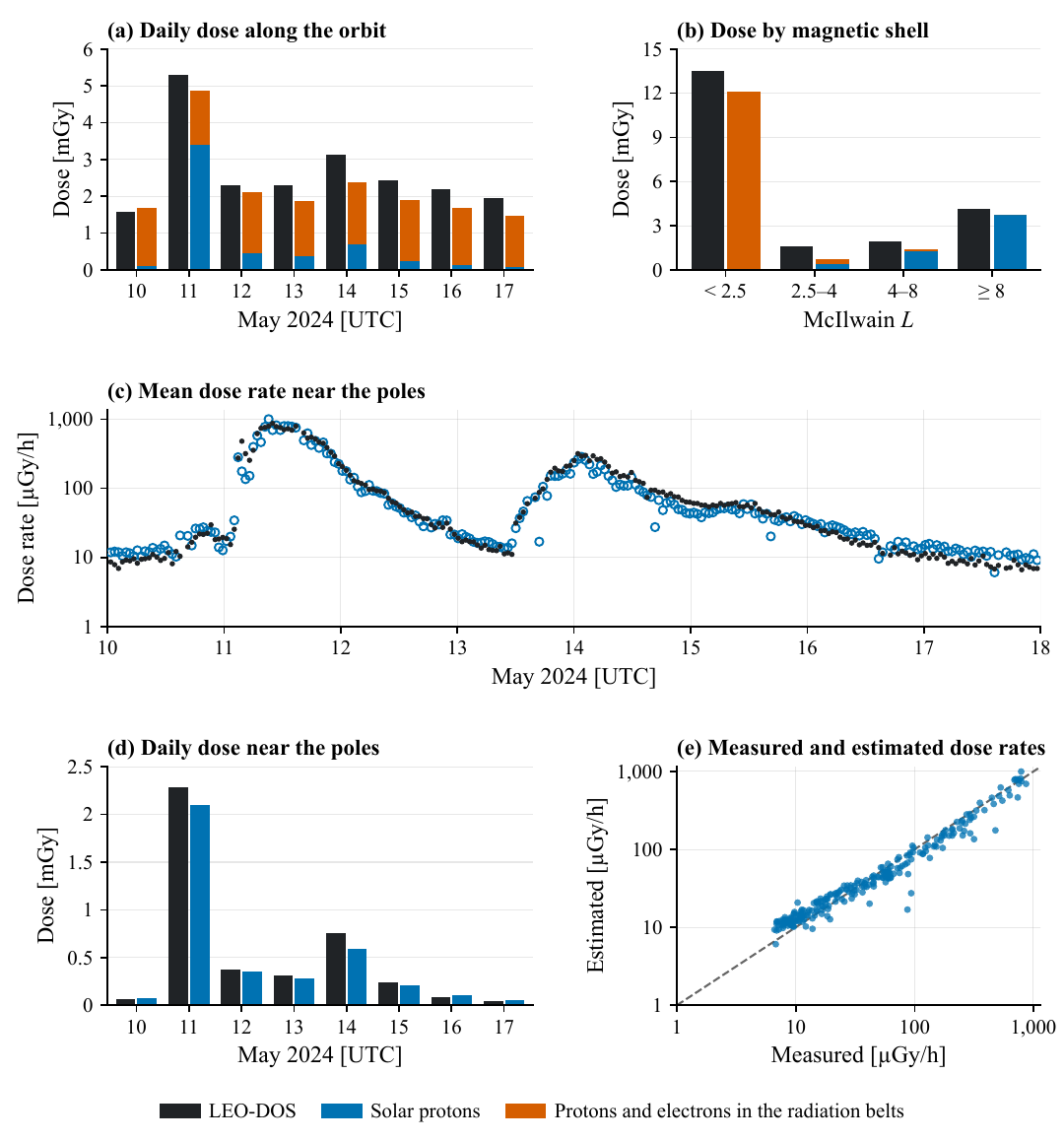}
\caption{The dose measured by LEO-DOS aboard NEXTSat-2 was compared with estimates by day (a) and magnetic shell (b) from 10 to 17~May 2024. Near the poles ($L\geq8$), dose rates were averaged over each crossing (c, e) and doses were summed by day (d).}
\label{fig:leo-dos}
\end{figure}
\endgroup

\begin{figure}[H]
\centering
\includegraphics[width=\linewidth]{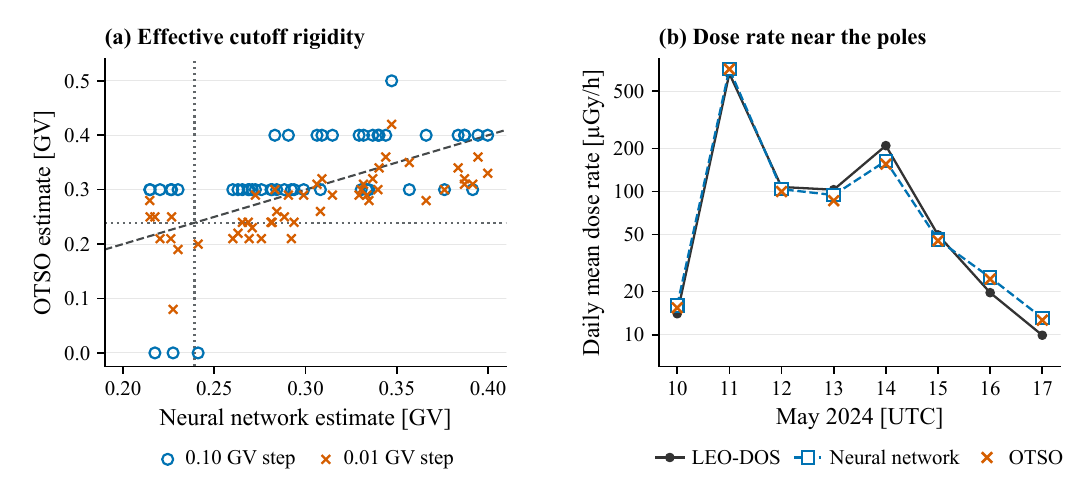}
\caption{The comparison of effective cutoff rigidity (a) is restricted to positions where the neural network estimate was close to the rigidity of a 30~MeV proton. Near the poles, daily mean dose rates calculated with each method were compared with LEO-DOS measurements aboard NEXTSat-2 (b).}
\label{fig:nextsat-cutoffs}
\end{figure}

The neural network and OTSO agreed on access for 30~MeV protons at 97.2\% of the 320 positions selected from 10 to 17~May. This comparison included positions where the rigidity of a 30~MeV proton fell within the penumbra. The separate comparison of rigidity steps in Figure~\ref{fig:nextsat-cutoffs}a included 49 positions near the cutoff for 30~MeV protons, 9 from 1--7~May and 40 from 10--17~May. Over these intervals, the estimated dose from solar protons was 52.1\% higher with a rigidity step of 0.01~GV than with the 0.10~GV step used for the U.S. satellites, while the estimates at 0.02 and 0.01~GV differed by less than 1\%.

\FloatBarrier

\section{Discussion}\label{sec:discussion}

\subsection{Storm timing and exposure to solar protons}

In LEO, \citeA{girgis_leo_2023} estimated higher doses and more memory upsets during a geomagnetic storm than under quiet conditions. Our estimates for LEO also differed considerably between simulations, although the intensity of the storm was the same. When Dst reached its minimum at the peak proton flux above 10~MeV, the median dose was higher in LEO and lower in GEO than when Dst reached its minimum 11.5~h later. The large percentage increase in LEO partly reflects the low median dose when Dst reached its minimum after the proton peak. Even when minimum Dst coincided with the proton peak, the median dose in LEO was only 2.6\% of that in GEO.

Although the median dose in LEO increased when the geomagnetic storm occurred 11.5~h earlier, nearly a third of the satellites in LEO received a lower dose. Similarly, the decrease in median dose in GEO did not apply to every satellite. Both the dose and the expected number of upsets decreased at TDRS~3, whereas both increased at TDRS~F5. An operator assessing the exposure of an individual satellite would therefore need to consider its position during the most intense part of the proton event, much as researchers account for the locations of substations when assessing the effects of geomagnetic storms on power grids in the United States \cite{bor_grid_2026,oughton_2026_major,wilkerson_gic_2026} and New Zealand \cite{oughton_new_zealand_2026}.

The higher cutoff rigidity at TDRS~3 during the proton peak in Figure~\ref{fig:history}a helps explain the decrease in dose. When minimum Dst occurred 11.5~h later, protons across the entire energy range examined could reach the satellite at the peak. When the two coincided, however, Earth's magnetic field excluded protons with energies below approximately 360~MeV. The magnitude of the decrease in dose in GEO remains uncertain since the storm intensity at minimum Dst exceeded the range of the T01 model.

The decrease in solar proton dose at TDRS~3 also explains why trapped electrons accounted for most of the dose when minimum Dst coincided with the proton peak. The mean electron and proton fluxes used to estimate the dose from the radiation belts were identical in both simulations. In MEO, the dose from the radiation belts exceeded that from solar protons at every satellite behind 0.508~mm of aluminum. However, \citeA{hands_radiation_2018} found that the difference between the electron and solar proton doses was much smaller behind 15~mm of aluminum than behind 0.5~mm. The relative contributions may therefore differ among components aboard the same spacecraft.

The 100-year return periods apply separately to peak proton flux and event fluence. Although the duration of the Bastille Day event was shortened, the 11.5~h interval between peak flux and minimum Dst in the first simulation was unchanged. Consequently, minimum Dst occurred later in the decay of the simulated proton flux than in July 2000. A short event may exceed the 100-year peak flux without exceeding the corresponding fluence, while a prolonged event with a lower peak may exceed the fluence alone. How often both return levels are exceeded during the same event remains unknown. An estimate of the 100-year dose in a given orbit would also require information on how often intense proton fluxes occur during each phase of a geomagnetic storm and where the satellite is at those times.

\subsection{Uncertainty in geomagnetic shielding}

A satellite in a polar orbit may be over the polar cap or near the equator when the proton flux peaks, depending on its position at the onset of the event. Where orbital angles were missing, the uncertainty in position affected the estimated dose and number of upsets for individual satellites. However, no choice of the missing angles could reverse the increase in median dose in LEO or the decrease in MEO and GEO when Dst reached its minimum at the proton peak. The same was true of the median expected number of upsets per bit. In HEO, orbital angles were missing for more than half of the satellites, so a different choice of angles could reverse the decreases in dose and memory upsets estimated for this group.

An error in cutoff rigidity near the proton peak may have a greater effect on dose than the same error several hours later. In particular, an overestimate of the cutoff may exclude protons with sufficient energy to penetrate the aluminum. The two methods differed more in their estimates of transmitted fluence when minimum Dst coincided with the proton peak. Consequently, the change in dose in the \emph{Hybrid} group may depend in part on the method used to estimate the cutoff. However, the increase in median dose in LEO and the decrease in GEO were also evident among satellites for which we used OTSO throughout the event.

Although we excluded the Gannon storm from training and validation, we had used it to select the network architecture. During this storm, agreement with OTSO was below 95\% when geomagnetic conditions were outside the training range. The 97.2\% agreement along the orbit of NEXTSat-2 refers to a different selection of positions during the same storm. That comparison included positions within the penumbra and gave greater weight to periods of high proton flux. The fleet calculations relied on OTSO alone outside the training range for altitude and geomagnetic conditions, whereas the comparisons in Table~S6 included neural network estimates outside the training range. Furthermore, the satellite positions correspond to January 2026, a year after the last storm used for training. The differences in dose and expected upsets for the 82 satellites therefore need not apply to the fleet as a whole.

Since the neural network was trained on OTSO calculations with T01, agreement between the two methods cannot establish how accurately T01 describes the magnetic field. This limitation is particularly relevant at minimum Dst during the Bastille Day storm, when Dst was outside the range of T01. At that time, the estimated extent of geomagnetic shielding in GEO differed considerably between T01 and the magnetic field model of \citeA{tsyganenko_sitnov_2005}, particularly on the nightside of Earth \cite{bor_proton_exposure_2026}.

\subsection{Spacecraft shielding and susceptibility of electronic components}

Protons arriving from different directions may encounter different amounts of shielding before reaching the same component. At TDRS~3, for example, the estimated dose at the center of a spherical aluminum shell was approximately three times that behind a flat plate of the same thickness irradiated from one side. This difference between geometries was much larger than the difference between the CSDA and SHIELDOSE-2 estimates for either geometry. In contrast, the upset estimates refer to a fixed path of 0.508~mm through the aluminum. A more detailed assessment of the dose received by an individual component would require information on its location within the spacecraft, the distribution of material around it, the directions of arrival of the protons and the secondary particles produced in the shielding.

The accumulated dose since launch is also relevant when assessing the susceptibility of a component to permanent damage \cite{hodson2021}. In each orbit, the median dose from the simulated solar proton event was less than 1\% of the median dose accumulated from the radiation belts since launch. This comparison depends on how long the satellites have been in orbit. The estimates in Tables~S4 and~S5 also depend on the January 2026 orbits, although satellite altitudes and inclinations may have changed considerably since launch. Moreover, the same geomagnetic conditions preceding the Bastille Day storm were used to estimate exposure during earlier solar proton events. The actual contribution of these events to the accumulated dose would depend on the location of each satellite and the extent of geomagnetic shielding during each event.

At TDRS~3, most of the expected upsets were attributable to protons that reached the chip with energies between 30 and 149~MeV, the range examined in the laboratory. At SensorSat, however, the geomagnetic cutoff excluded protons in the energy range tested in the laboratory. The estimated number of upsets therefore depended entirely on extrapolation of the response of the IDT~7164 and on the number of protons with energies approaching 10~GeV. The proportion of protons above 100~MeV that reached these energies was held constant throughout the simulation, since the spectral parameters were estimated from the fluence accumulated over the entire Bastille Day event. The contribution from protons above 10~GeV remains unknown.

Although our estimate of the upset rate at TDRS~3 agreed closely with that obtained with OMERE, both estimates refer to the IDT~7164 exposed to the same proton spectrum. The number of upsets aboard a satellite also depends on the type of memory installed and the number of bits susceptible to an upset. A comparison with upsets recorded in flight would therefore require information on the memory in use, its shielding and the times at which the errors occurred.

\subsection{Dose measurements aboard NEXTSat-2}

Near the poles, the estimated dose from solar protons alone was close to the dose measured by LEO-DOS during the Gannon storm. At $L<2.5$, however, the estimated dose was well below the measured dose even when all incident solar protons could reach the satellite. An overestimate of geomagnetic shielding alone cannot explain this difference. In this part of the orbit, the contribution of protons trapped in the inner radiation belt accounted for most of the difference, whereas at $2.5\leq L\leq4$ the combined dose remained well below the measured dose.

Although the estimated solar proton dose accumulated over all polar passes was lower than the measured dose, the estimated mean dose rate exceeded the measured rate during approximately half of the passes. Overestimates during some passes therefore partly offset underestimates during others. Moreover, the estimated dose was sensitive to the interval between successive rigidities examined with OTSO near the cutoff for 30~MeV protons. The finer steps were examined only near the cutoff for 30~MeV protons, so the increase in dose at these positions cannot be applied to the fleet. Furthermore, we calculated the cutoff every 2~min along the orbit of NEXTSat-2, compared with every 15~min for the fleet. A satellite in LEO can enter or leave a region of proton access between successive calculations. The comparison with LEO-DOS therefore provides little information on how much dose may be missed or overestimated during those intervals.

During the storm, \citeA{jung_dose_2026} reported a decrease in the daily mean dose rate attributable to protons in the inner radiation belt, whereas we estimated the dose from the radiation belts with the mean proton and electron fluxes from AP9 and AE9, respectively. Changes in the radiation belts during the storm, the contribution from galactic cosmic rays and the approximation of the plastic surrounding the sensor with aluminum may each account for part of the discrepancy. The measurements from a single satellite during one storm are insufficient to distinguish their individual contributions.

\section{Conclusions}\label{sec:conclusions}

In both simulations of the 100-year solar proton scenario, the median dose in silicon from solar protons and the median expected number of upsets per bit were lowest in LEO. During the Bastille Day event of July 2000, Dst reached its minimum 11.5~h after the peak proton flux above 10~MeV. When we shifted the geomagnetic storm 11.5~h earlier so that minimum Dst coincided with the proton peak, both estimates were higher in LEO but lower in MEO, GEO and HEO. Even with this increase, the median dose in LEO was only 2.6\% of that in GEO. At TDRS~3, solar protons accounted for 65.3\% of the combined dose from solar protons and particles in the radiation belts when minimum Dst occurred 11.5~h after the proton peak, compared with 11.6\% when the two coincided. In MEO, however, particles in the radiation belts contributed more to the dose than solar protons at every satellite in both simulations.

There are several limitations to this study. The intensity of the storm at minimum Dst exceeded the range of the magnetic field model, so the magnitude of the decrease in dose in GEO remains uncertain. In HEO, the direction of the change could depend on the orbital angles assigned to satellites with incomplete orbital data. Furthermore, we used the same aluminum shielding and IDT~7164 memory chip for every satellite, although the shielding and type of memory vary among spacecraft. In some low Earth orbits, the estimated number of upsets depends entirely on extrapolation beyond the 30--149~MeV range tested in the laboratory. Even when an upset occurs, the onboard computer may correct the error before the affected data are used, and if transmission stops, another satellite or a terrestrial network may still provide the service. Future work with satellite operators could compare the timing of memory errors and spacecraft anomalies with records of service interruptions to determine how often users lose service during solar proton events and for how long.

\clearpage
\section*{Open Research}

The proton fluxes and geomagnetic conditions used in this study are described by \citeA{bor_proton_exposure_2026}, and the return levels and geomagnetic cutoff rigidities are available at \url{https://doi.org/10.5281/zenodo.25362595}. The proton measurements for the Bastille Day event are from version 3.2 of the SEPEM Reference Data Set \cite{crosby_sepem_2015,esa_sepem_rds_2022}, while the satellite orbital elements and ownership information are from Space-Track \cite{space_track} and the General Catalog of Artificial Space Objects \cite{mcdowell_gcat_2020,gcat_catalog,gcat_payload}. The proton stopping powers and ranges in aluminum and silicon are available from NIST through PSTAR \cite{berger_stopping_2017}. The measured upset cross sections and fitted parameters for the IDT~7164 are in Tables~1 and~2 of \citeA{stapor1990}, respectively. The mean fluxes of protons and electrons in the radiation belts were estimated with AP9 and AE9 in IRENE \cite{ginet_ae9_2013,irene_api_2024}.

The May 2024 dose measurements aboard NEXTSat-2 are available from \citeA{jung_leodos_2025}, and the GOES-16 proton fluxes are available from NOAA \cite{kress_seiss_2018}. We obtained the orbital elements of NEXTSat-2 (NORAD 56743) through SatChecker \cite{satchecker}, the solar wind measurements from NASA's OMNIWeb service \cite{nasa_omniweb} and the provisional Dst indices from the World Data Center for Geomagnetism, Kyoto \cite{kyoto_dst}.

The Zenodo DOI for the dose estimates, expected memory upsets and neural network weights is \url{https://doi.org/10.5281/zenodo.25581120}.

\section*{Conflict of Interest}
The authors declare that this research was conducted in the absence of any commercial or financial relationships that could be construed as a potential conflict of interest.

\clearpage
\bibliography{references}

\end{document}

\begin{center}
{\small SUPPORTING INFORMATION\par}
\medskip
{\large\bfseries Proton Dose and Single Event Upset Calculations for the United States Satellite Fleet Under a 100-Year Solar Energetic Particle Scenario\par}
\medskip
{\small D. Bor, E. J. Oughton, R. S. Weigel, and D. Thomas\par}
\end{center}
\subsection*{Orbital data and sensitivity to the proton spectrum}
\noindent The orbital regimes are low Earth orbit (LEO), medium Earth orbit (MEO), geosynchronous orbit (GEO) and highly elliptical orbit (HEO). The disturbance storm time (Dst) index reaches its minimum either 11.5~h after the peak proton flux above 10~MeV or at the peak. The two simulations cover the same 49.5~h of the proton event.

\begin{table}[H]
\centering\small
\caption{U.S. satellites by orbit, method and availability of orbital angles. The Direct group includes satellites with OTSO calculations at every position. In the Hybrid group, some cutoffs were estimated with the neural network.}
\label{tab:coverage}
\resizebox{\linewidth}{!}{\begin{tabular}{lrrrrr}
\toprule
Orbit & Total & OTSO only & OTSO and network & Complete orbital data & Missing angles \\
\midrule
LEO & 10,367 & 963 & 9,404 & 10,125 & 242 \\
MEO & 35 & 18 & 17 & 34 & 1 \\
GEO & 170 & 36 & 134 & 128 & 42 \\
HEO & 11 & 11 & 0 & 4 & 7 \\
\bottomrule
\end{tabular}
}
\end{table}

\begin{table}[H]
\centering\small
\caption{Absolute differences in dose [rad(Si)] and upsets per bit at the effective cutoff $R_c$ between a power law (B) and a power law with an exponential rollover (C) above 100~MeV. The last column compares the lower and upper cutoffs for B. Each satellite contributes two comparisons to $n$, one per storm timing.}
\label{tab:sensitivity}
\resizebox{\linewidth}{!}{\begin{tabular}{llrrrr}
\toprule
Method & Quantity & $n$ & \shortstack{Median\\$|C-B|$} & \shortstack{95th percentile\\$|C-B|$} & \shortstack{Median difference\\lower vs. upper cutoff} \\
\midrule
Direct & Dose & 2056 & $3.871\times10^{-4}$ & 0.01742 & $4.978\times10^{-3}$ \\
Direct & Upsets & 2056 & $7.764\times10^{-10}$ & $2.748\times10^{-8}$ & $2.516\times10^{-9}$ \\
Hybrid & Dose & 19110 & $6.416\times10^{-4}$ & 0.01402 & 0.1756 \\
Hybrid & Upsets & 19110 & $1.202\times10^{-9}$ & $1.340\times10^{-8}$ & $1.136\times10^{-8}$ \\
\bottomrule
\end{tabular}
}
\end{table}

\begin{table}[H]
\centering\small
\caption{Median ratios for 82 satellites at the lower and upper limits of the 90\% bootstrap intervals for peak flux and event fluence. Each dose or upset estimate is divided by its value at the 100-year return levels, with spectrum~B and $R_c$ in both calculations.}
\label{tab:bounds}
\resizebox{\linewidth}{!}{\begin{tabular}{llrrrr}
\toprule
Orbit & Minimum Dst & Dose, lower & Dose, upper & Upsets, lower & Upsets, upper \\
\midrule
LEO & 11.5~h after peak & 0.5635 & 1.602 & 0.5079 & 1.134 \\
LEO & At peak & 0.5941 & 1.556 & 0.5132 & 1.102 \\
MEO & 11.5~h after peak & 0.5397 & 1.782 & 0.4311 & 1.259 \\
MEO & At peak & 0.5999 & 1.612 & 0.476 & 1.154 \\
GEO & 11.5~h after peak & 0.5094 & 1.825 & 0.4293 & 1.337 \\
GEO & At peak & 0.6837 & 1.278 & 0.5182 & 0.8225 \\
HEO & 11.5~h after peak & 0.5371 & 1.774 & 0.4825 & 1.333 \\
HEO & At peak & 0.6141 & 1.647 & 0.5439 & 1.188 \\
\bottomrule
\end{tabular}
}
\end{table}
\clearpage
\subsection*{Solar protons and particles in the radiation belts}

\begin{table}[H]
\centering\small
\caption{Events between launch and 7~April 2025 for 75 U.S. satellites. The fluence above 30~MeV is omnidirectional [protons~cm$^{-2}$]. The dose in silicon [rad(Si)] was estimated with full proton access and with the effective cutoffs preceding the Bastille Day storm.}
\label{tab:prior}
\resizebox{\linewidth}{!}{\begin{tabular}{lrrrrrrr}
\toprule
Orbit & $n$ & \shortstack{Events\\min.} & \shortstack{Events\\max.} & \shortstack{Median fluence\\$>$30 MeV} & \shortstack{Median dose\\full access} & \shortstack{Median dose\\pre-storm $R_c$} & \shortstack{Max. dose\\pre-storm $R_c$} \\
\midrule
LEO & 27 & 1 & 90 & $4.078\times10^{8}$ & 1437 & 122.2 & 1039 \\
MEO & 17 & 33 & 171 & $2.031\times10^{9}$ & 4801 & 1939 & 8516 \\
GEO & 20 & 9 & 226 & $1.480\times10^{9}$ & 3626 & 957.8 & $1.955\times10^{4}$ \\
HEO & 11 & 42 & 159 & $2.031\times10^{9}$ & 4801 & 3763 & $1.256\times10^{4}$ \\
\bottomrule
\end{tabular}
}
\end{table}

\begin{table}[H]
\centering\small
\caption{Dose in silicon [rad(Si)] behind 0.508~mm of aluminum. The dose from the radiation belts includes trapped protons, trapped electrons and bremsstrahlung X-rays produced in the shielding. The two simulations use the same radiation belt fluxes. Percentages refer to individual satellites over 49.5~h, while the final column in (a) covers the period since launch.}
\label{tab:background_orbit}
\noindent\textbf{(a) Median doses and percentage of satellites receiving most of their dose from solar protons}\par\smallskip
\resizebox{\linewidth}{!}{\begin{tabular}{lrrrrrrr}
\toprule
Orbit & $n$ & \shortstack{Solar\\11.5 h later} & \shortstack{Solar\\at peak} & \shortstack{Trapped\\49.5 h} & \shortstack{Solar $>$ trapped\\11.5 h later (\%)} & \shortstack{Solar $>$ trapped\\at peak (\%)} & \shortstack{Trapped\\since launch} \\
\midrule
LEO & 10367 & 1.95 & 16.61 & 21.78 & 22.8 & 49.7 & 4308 \\
MEO & 35 & 1922 & 1421 & 5093 & 0.0 & 0.0 & $1.096\times10^{7}$ \\
GEO & 170 & 1641 & 642.3 & 2536 & 34.7 & 18.8 & $4.922\times10^{6}$ \\
HEO & 11 & 3654 & 1353 & 1556 & 81.8 & 45.5 & $5.165\times10^{6}$ \\
\bottomrule
\end{tabular}
}
\par\medskip
\noindent\textbf{(b) Dose by source over 49.5~h}\par\smallskip
\resizebox{\linewidth}{!}{\begin{tabular}{llrrrrr}
\toprule
Satellite & Minimum Dst & \shortstack{Solar\\protons} & \shortstack{Trapped\\protons} & \shortstack{Trapped\\electrons} & Bremsstrahlung & Total \\
\midrule
TDRS~3 & 11.5~h after peak & 3941 & 0 & 2083 & 10.57 & 6035 \\
TDRS~3 & At peak & 274.4 & 0 & 2083 & 10.57 & 2368 \\
SensorSat & 11.5~h after peak & $1.222\times10^{-7}$ & 0.05863 & 0.05968 & $4.616\times10^{-4}$ & 0.1188 \\
SensorSat & At peak & $3.181\times10^{-7}$ & 0.05863 & 0.05968 & $4.616\times10^{-4}$ & 0.1188 \\
\bottomrule
\end{tabular}
}
\end{table}
\subsection*{Comparison with OTSO}

\begin{table}[H]
\centering\small
\renewcommand{\arraystretch}{1.04}
\caption{Absolute differences between estimates from the neural network and direct tracing with OTSO. The lower ($R_l$), effective ($R_c$) and upper ($R_u$) cutoff rigidities were compared along 191 trajectories. Dose and expected upsets per bit were compared for 82 U.S. satellites. Both storm timings are included.}
\label{tab:model}
\begin{tabular}{llrr}
\toprule
Quantity & Unit & Median absolute error & 95th percentile \\
\midrule
Rl & GV & 0.05769 & 0.5011 \\
Rc & GV & 0.05278 & 0.3753 \\
Ru & GV & 0.05235 & 0.3953 \\
Dose in silicon & rad(Si) & 76.73 & 1214 \\
Memory upsets & per bit & $4.373\times10^{-7}$ & $5.269\times10^{-6}$ \\
\bottomrule
\end{tabular}

\end{table}

\clearpage
\subsection*{Comparison with SHIELDOSE-2}
\begin{table}[H]
\centering\small
\renewcommand{\arraystretch}{0.88}
\caption{Primary proton dose in silicon [rad(Si)] at TDRS~3 over 53.5~h. The continuous slowing down approximation (CSDA) and SHIELDOSE-2 calculations use the same spectrum and 0.508~mm of aluminum.}
\label{tab:transport}
\begin{tabular}{lrrr}
\toprule
Geometry & CSDA, rad(Si) & SHIELDOSE-2, rad(Si) & CSDA / SHIELDOSE-2 \\
\midrule
Sphere & $1.236\times10^{4}$ & $1.227\times10^{4}$ & 1.007 \\
Aluminum plate & 3928 & 3957 & 0.9926 \\
\bottomrule
\end{tabular}

\end{table}

\subsection*{Dose and memory upsets by orbit and method}
\begin{table}[H]
\centering\small
\caption{Solar proton dose in silicon and expected upsets per bit in the IDT~7164 over 49.5~h behind 0.508~mm of aluminum (spectrum~B, $R_c$). Percentage changes are relative to the median with minimum Dst 11.5~h after the proton peak. All satellites in HEO were in the Direct group.}
\label{tab:orbit_ranges}
\setlength{\tabcolsep}{3pt}
\renewcommand{\arraystretch}{1.00}
\textbf{(a) Ionizing dose in silicon [rad(Si)]}\par\smallskip
\resizebox{\linewidth}{!}{\begin{tabular}{@{}llrrrrrrr@{}}
\toprule
& & \multicolumn{3}{c}{Minimum Dst 11.5~h after peak} & \multicolumn{3}{c}{Minimum Dst at peak} & Change in \\
\cmidrule(lr){3-5}\cmidrule(lr){6-8}
Orbit & Method & Min. & Median & Max. & Min. & Median & Max. & median (\%) \\
\midrule
LEO & All & $7.729\times10^{-8}$ & 1.95 & 1437 & $2.823\times10^{-7}$ & 16.61 & 1309 & $+751.8$ \\
 & Direct & $1.222\times10^{-7}$ & 1.284 & 1406 & $3.181\times10^{-7}$ & 2.227 & 1309 & $+73.5$ \\
 & Hybrid & $7.729\times10^{-8}$ & 2.02 & 1437 & $2.823\times10^{-7}$ & 26.98 & 1261 & $+1{,}235.9$ \\
\addlinespace
MEO & All & 41.28 & 1922 & 2732 & 297.2 & 1421 & 2441 & $-26.1$ \\
 & Direct & 41.28 & 1935 & 2732 & 313.9 & 1314 & 2303 & $-32.1$ \\
 & Hybrid & 881.9 & 1751 & 2531 & 297.2 & 1592 & 2441 & $-9.0$ \\
\addlinespace
GEO & All & 39.97 & 1641 & 4124 & 113.1 & 642.3 & 3926 & $-60.9$ \\
 & Direct & 237.5 & 1479 & 4113 & 116 & 1253 & 3832 & $-15.2$ \\
 & Hybrid & 39.97 & 1745 & 4124 & 113.1 & 473.5 & 3926 & $-72.9$ \\
\addlinespace
HEO & Direct & 614.9 & 3654 & 4121 & 176 & 1353 & 4074 & $-63.0$ \\
\bottomrule
\end{tabular}
}
\par\medskip
\textbf{(b) Expected upsets per bit}\par\smallskip
\resizebox{\linewidth}{!}{\begin{tabular}{@{}llrrrrrrr@{}}
\toprule
& & \multicolumn{3}{c}{Minimum Dst 11.5~h after peak} & \multicolumn{3}{c}{Minimum Dst at peak} & Change in \\
\cmidrule(lr){3-5}\cmidrule(lr){6-8}
Orbit & Method & Min. & Median & Max. & Min. & Median & Max. & median (\%) \\
\midrule
LEO & All & $1.793\times10^{-13}$ & $2.898\times10^{-8}$ & $7.389\times10^{-6}$ & $6.557\times10^{-13}$ & $3.510\times10^{-7}$ & $6.958\times10^{-6}$ & $+1{,}111.1$ \\
 & Direct & $2.835\times10^{-13}$ & $1.296\times10^{-8}$ & $7.090\times10^{-6}$ & $7.393\times10^{-13}$ & $5.284\times10^{-8}$ & $6.958\times10^{-6}$ & $+307.5$ \\
 & Hybrid & $1.793\times10^{-13}$ & $3.410\times10^{-8}$ & $7.389\times10^{-6}$ & $6.557\times10^{-13}$ & $4.076\times10^{-7}$ & $6.865\times10^{-6}$ & $+1{,}095.4$ \\
\addlinespace
MEO & All & $1.937\times10^{-6}$ & $1.068\times10^{-5}$ & $1.497\times10^{-5}$ & $3.802\times10^{-6}$ & $9.716\times10^{-6}$ & $1.344\times10^{-5}$ & $-9.0$ \\
 & Direct & $1.937\times10^{-6}$ & $1.092\times10^{-5}$ & $1.465\times10^{-5}$ & $4.113\times10^{-6}$ & $8.815\times10^{-6}$ & $1.344\times10^{-5}$ & $-19.3$ \\
 & Hybrid & $7.388\times10^{-6}$ & $1.005\times10^{-5}$ & $1.497\times10^{-5}$ & $3.802\times10^{-6}$ & $9.807\times10^{-6}$ & $1.256\times10^{-5}$ & $-2.4$ \\
\addlinespace
GEO & All & $4.306\times10^{-6}$ & $1.360\times10^{-5}$ & $2.110\times10^{-5}$ & $2.833\times10^{-6}$ & $7.270\times10^{-6}$ & $2.068\times10^{-5}$ & $-46.6$ \\
 & Direct & $5.243\times10^{-6}$ & $1.032\times10^{-5}$ & $2.076\times10^{-5}$ & $2.833\times10^{-6}$ & $1.069\times10^{-5}$ & $1.985\times10^{-5}$ & $+3.5$ \\
 & Hybrid & $4.306\times10^{-6}$ & $1.391\times10^{-5}$ & $2.110\times10^{-5}$ & $3.205\times10^{-6}$ & $7.049\times10^{-6}$ & $2.068\times10^{-5}$ & $-49.3$ \\
\addlinespace
HEO & Direct & $6.943\times10^{-6}$ & $1.658\times10^{-5}$ & $2.098\times10^{-5}$ & $3.523\times10^{-6}$ & $9.549\times10^{-6}$ & $2.011\times10^{-5}$ & $-42.4$ \\
\bottomrule
\end{tabular}
}
\end{table}